# Protective-Action-Decision-Making during Rapid-Onset Hazards: Critical Decision Sequences and Concerns among Households and Small Businesses in Oklahoma

Samiha Karim Subah[1], Richa Bhattarai[1], Shiko Wanjiku Gachunga[1], Hugh Gladwin[2], Arif Mohaimin Sadri[1*]

[1]School of Civil Engineeering and Environmental Science, University of Oklahoma, Norman,73019, Oklahoma, USA.
[2]Department of Global and Sociocultural Studies, Florida International University, Miami, 33199, Florida, USA.

*Corresponding author(s). E-mail(s): sadri@ou.edu;
Contributing authors: samiha.karim.subah-1@ou.edu; richa.bhattarai@ou.edu; faith.w.gachunga-1@ou.edu; hugh.gladwin@gmail.com;

**Abstract**

Effective risk communication and timely protective action are critical for reducing disaster risk, particularly during rapid-onset hazards such as tornadoes. However, limited attention has been given to understanding how households and small business owners make sequential protective-action decisions under time-sensitive conditions. This study examines protective-action decision-making during major tornado events in Oklahoma using 109 semi-structured interviews with affected household members and small-business owners. Interview transcripts were analyzed using qualitative thematic analysis to identify key behavioral, social, and contextual factors. Guided by the Protective Action Decision Model (PADM), individual behavioral decision trees were constructed for each interview and subsequently synthesized into consolidated household and small-business decision trees to capture decision pathways from warning reception through post-disaster recovery. Findings reveal that warning delays, unexpected hazard timing, shelter accessibility, household responsibilities, and physical limitations influenced the timing and sequence of protective actions. Trust and community networks supported warning verification and resource sharing played a critical role as well.

While households primarily prioritized immediate safety and sheltering, small-business owners faced additional challenges related to infrastructure disruptions, operational continuity, and financial recovery. By integrating qualitative thematic analysis with decision-tree modeling, this study provides an interpretable framework for understanding how behavioral and contextual factors interact across sequential protective-action decisions. The findings offer practical insights for improving risk communication, strengthening community-based support networks, and identifying critical intervention points to enhance household and small-business disaster preparedness, response, and recovery.

# 1 Introduction

## 1.1 Increasing Impacts of Disasters in the United States

In recent years, the United States has experienced a series of devastating natural disasters that have resulted in substantial loss of life, widespread infrastructure damage, and long-term community disruption. Tornadoes continue to pose substantial risk to communities across United States, with 2024 ranking among the most active tornado years on record and producing nearly 1,800 confirmed tornadoes across the country [1].Recent advances in meteorological forecasting and warning systems have substantially improved tornado prediction and hazard communication. The April 23, 2026, warnings progressed from enhanced outlooks and tornado watches to a tornado emergency, providing approximately 12 minutes of lead time before touchdown [2]. Despite reaching EF4 intensity (170-175 mph), destroying more than 40 homes along a 9.5-mile path, the tornado resulted in zero fatalities. The absence of fatalities during this event highlights the potential importance of the combined effects of timely warnings, effective communication by meteorologists and emergency managers, widespread shelter availability, and protective actions taken by residents. Nevertheless, such events also demonstrate that successful outcomes depend not only on forecast accuracy but also on how individuals interpret, trust, and respond to warning information under rapidly evolving conditions [3]. According to the Sendai Framework for Disaster Risk Reduction 2015-2030, effective disaster preparedness requires not only timely and accessible warning information but also an understanding of behavioral and contextual factors that influence protective-action decisions during rapidly evolving hazards [4].

## 1.2 Disaster Risk Communication

Disaster risk communication involves both top-down mechanisms, such as interactions between government agencies and emergency management organizations, and bottom-up processes driven by social networks and community interactions. The dynamic interplay between these actors across multiple spatial and temporal scales often influences the effectiveness of disaster preparedness and response [5–8]. Despite frequent exposure to hazards such as tornadoes and flooding, disaster-prone communities such as Oklahoma continue to face challenges of preparedness and resilience [9, 10].

Recent research has highlighted tornado warning information as a “new ecology” of communication, in which mobile applications, Wireless Emergency Alerts (WEAs), social media platforms, and interpersonal communication coexist with traditional warning sources such as sirens and broadcast media. These technologies encourage residents to verify warning information through multiple communication channels while balancing considerations of speed, credibility, and relevance. The National Weather Service (NWS) remains among the most trusted sources of weather information, followed by local television meteorologists and emergency managers, whereas social media and informal networks are often used as supplementary sources for confirmation and localized information [11, 12]. However, reception and comprehension of the warning do not necessarily translate into timely protective action. Although nearly 80% of the respondents in a previous study correctly distinguished between tornado watches and warnings, approximately 30% believed they had between one and 24 hours to respond after a tornado warning,revealing a substantial gap between receiving warning information and understanding its urgency[13]. Research further indicate that protective action decisions are influenced by risk perception, trust, prior experiences, and information-seeking behaviors [14–16]. Moreover, specific protective-action guidance in tornado warning messages improved participants’ understanding, ability to decide what to do, and perceived response efficacy[17]. Previous warning experiences can further influence how individuals interpret and respond to subsequent tornado warnings. Jauernic and Van Den Broeke found that tornado warning perceptions and protective responses were associated with individuals’ prior knowledge, risk perceptions, and information-seeking and confirmation behaviors [18]. Similarly, Ripberger et al. demonstrated that perceived inaccuracies in tornado warning systems, including false alarms and missed events, can influence perceptions of warning-system credibility [19]. Collectively, these studies suggest that effective risk communication requires more than timely warning dissemination; it must also support warning interpretation, credibility assessment, and actionable responses[11, 12, 19–23]. These processes are interconnected and may unfold sequentially as individuals asses evolving threats and decide whether and how to respond. This provides a foundation for examining protective-action decision making through the Protective Action Decision Model (PADM), discussed in the following section.

## 1.3 Protective Action, Trust, and Community Resilience: Existing Frameworks and Limitations

The Protective Action Decision Model (PADM) developed by Lindell and Perry provides a process-oriented framework for understanding how individuals progress from receiving and interpreting hazard information to assessing risk, evaluating protective alternatives, and implementing protective actions [24]. The model proposes that people process environmental cues, social cues, and warning messages before evaluating risks and selecting protective actions such as evacuation or sheltering. Although PADM provides a comprehensive explanation of individual decision-making, it gives comparatively limited attention to broader social processes, including trust formation, information diffusion through social networks, and collective behavioural responses during disasters.

The sequential structure of the PADM is particularly relevant for reconstructing protective-action pathways from qualitative interview data. The model conceptualizes protective-action decision-making as a progression from receiving and interpreting environmental or social cues to assessing threat, evaluating protective alternatives, and implementing a response [25]. This process-oriented perspective is consistent with earlier ethnographic decision-tree research by Gladwin et al. [26], who demonstrated that household hurricane evacuation decisions can be reconstructed from qualitative interviews and integrated into a general decision model. Subsequent research has further shown that protective-action decisions depend on factors such as risk perception, warning information, evacuation logistics, available resources, and the physical and social context in which decisions are made [27–30]. Building on this body of research, the present study uses PADM-informed behavioral variables to organize participants’ tornado experiences into sequential decision pathways and construct an interpretable behavioral decision-tree framework.

The Disaster Resilience of Place (DROP) model developed by Cutter et al. [31] complements PADM by emphasizing place-based resilience and the influence of social, economic, institutional, infrastructural, and environmental characteristics on disaster outcomes. However, the framework does not explicitly explain how information propagates through social networks, how trust develops between individuals and institutions, or how communities coordinate resource sharing during disasters.

Similarly, Gladwin et al. [32] demonstrated that disaster decision-making is fundamentally a social process influenced by trust, household interactions, and community relationships. Nevertheless, this work predates the widespread adoption of smartphones and social media and therefore does not fully capture contemporary communication environments in which official warning systems and online social networks interact dynamically during tornado events.

Existing frameworks identify the factors influencing protective behavior but do not explicitly represent the temporal order and interdependency of decisions from warning receipt to recovery. This limitation is particularly important for tornadoes, where protective actions must often be made within minutes. Behavioral decision tree models provide a transparent approach for capturing these time-sensitive decision sequences and identifying critical decision points. This study aims to develop a comprehensive understanding of household and small-business protective-action decision-making during major tornado events in Oklahoma by examining how individuals receive, interpret, trust, verify, and act upon warning information throughout the disaster lifecycle. Using 109 semi-structured interviews, the study identifies the behavioral, social, and contextual factors that influence protective actions, including risk perception, information sources, trust, communication networks, resource sharing, decision points, and post-disaster recovery. This study seeks to address three key research questions: (1) How do households and small-business owners make sequential protective-action decisions across different phases of tornado events, from warning reception to post-disaster recovery? (2) How do risk perception, warning timing, information trust, shelter accessibility, and resource constraints influence the timing and pathways of protective-action decisions? (3) How do these decision pathways differ between households and small-business owners?

# 2 Methods

## 2.1 Study Design

This study involved qualitative interviews with individuals affected by tornado events in Oklahoma. To facilitate purposeful recruitment, geographic regions in Oklahoma that were significantly affected by the 2024 tornado events were identified based on a review of publicly available disaster impact reports, emergency management bulletins, and reliable data from NOAA (National Oceanic and Atmospheric Administration)[1, 33]. The identified locations included Oklahoma City, Harrah, Choctaw, Sulphur and Norman with high Tornado Impact Factor (EF 3 and EF 4) as illustrated in Figure 1.It also illustrates the spatial variation in perceived tornado risk across Oklahoma, including the selected study areas, using a five-point risk perception scale (1–5) derived from the 2024 Oklahoma Meso-Scale Integrated Socio-Geographic Network (M-SISNet) household survey. [34].These locations served as critical sampling sites to ensure participants had firsthand experience with tornadoes, thereby aligning with the study’s emphasis on experiential depth and contextual relevance.

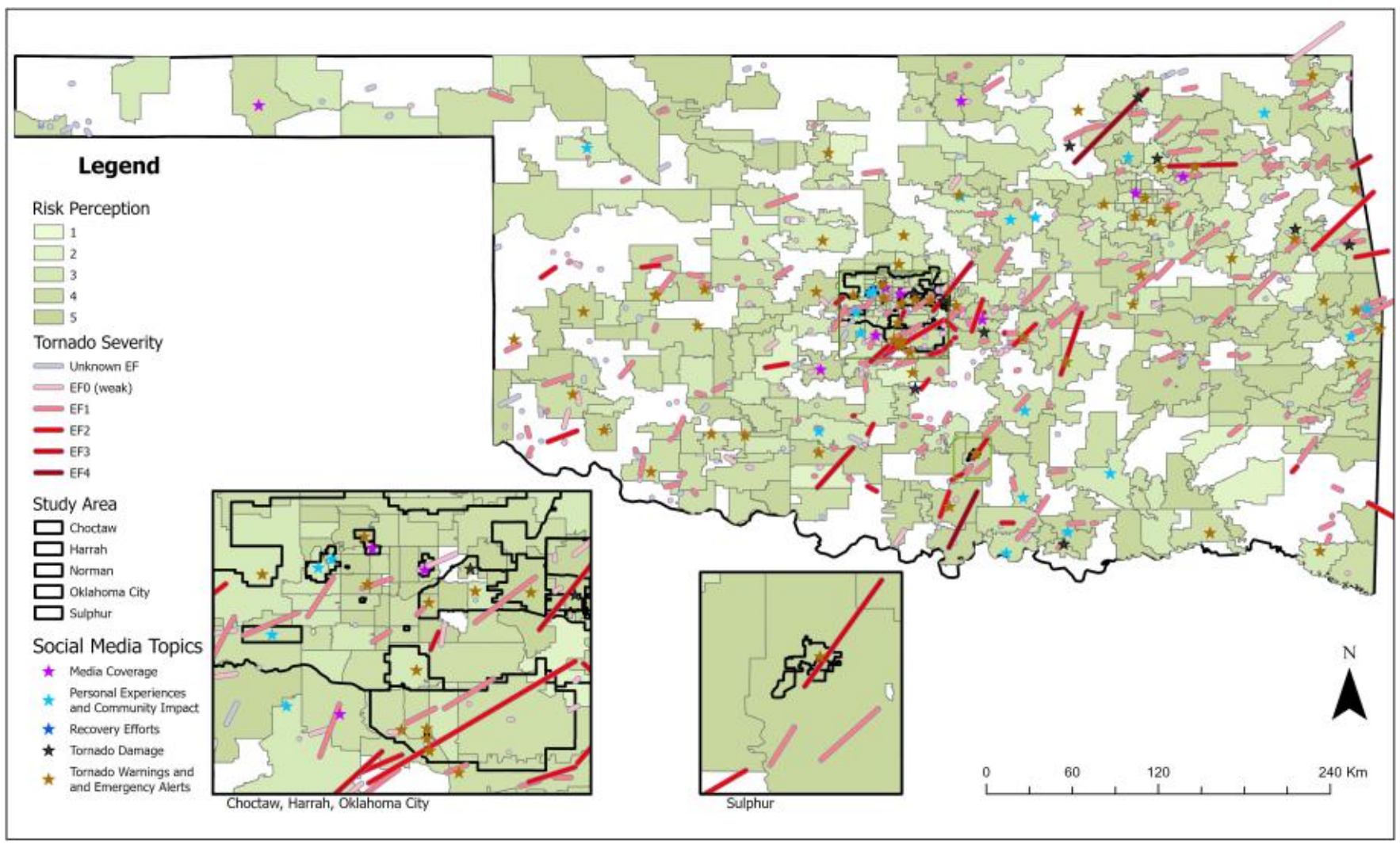

**Fig. 1** Spatial distribution of tornado risk perception, social media topics and historical tornado paths in Oklahoma.

## 2.2 Data Collection

A total of 109 semi-structured interviews were conducted with participants consisting primarily of households and small-business owners who were directly affected by the tornadoes or received official tornado warnings during the events. Participants represented a range of demographic backgrounds, household compositions, housing types, and previous tornado experiences, providing diverse perspectives on protective action decision-making. Open-ended questions allowed participants to describe their experiences in their own words while ensuring consistency across interviews. Interviews were conducted either in person or virtually, depending on participant availability and accessibility, and typically lasted between 45 and 90 minutes. All interviews were audio-recorded with participants’ informed consent, professionally transcribed verbatim, de-identified to protect participant confidentiality.The research was conducted in accordance with the ethical guidelines and requirements of the Institutional Review Board (IRB) at the University of Oklahoma.

## 2.3 Ethics Declaration

### 2.3.1 Approval for Human Experiments

All methods were carried out in accordance with relevant guidelines and regulations governing research involving human participants, specifically 45 CFR 46. All research protocols were approved by the Institutional Review Board for the Protection of Human Subjects at the University of Oklahoma (IRB No. 16919).

### 2.3.2 Informed Consent to Participate

Informed consent was obtained from all participants prior to their participation in the study. To ensure participant privacy and confidentiality, all interview transcripts were anonymized, and personally identifiable information was removed from the manuscript, figures, tables, and supplementary materials.

## 2.4 Qualitative Analysis

Interview transcripts were analyzed using an inductive thematic analysis approach supported by *NVivo* (Version 15). Following transcription and anonymization, all transcripts were imported into *NVivo* to facilitate systematic coding, data organization, and retrieval[35]. The analysis followed an iterative process informed by the principles of Constant Comparative Analysis (CCA), allowing codes and emerging concepts to be continuously compared within and across interviews throughout the analytical process[36].

Initially, each transcript was read multiple times to achieve data familiarization and identify meaningful segments related to participants’ experiences before, during, and after the 2024 tornado events. Open coding was then conducted to generate descriptive codes directly from participants’ narratives without imposing predetermined categories [37]. Codes representing similar concepts were iteratively refined and grouped into broader categories through constant comparison across transcripts.

Subsequently, axial coding was performed to identify relationships among categories and organize them into higher-order themes and sub-themes (see supplementary material SM1). This process enabled the researchers to examine how participants’ experiences of warning reception, risk perception, trust, communication, protective action, resource sharing, and recovery were interconnected across different disaster phases [38]. Throughout the analysis, themes were continuously refined through repeated comparison with the original transcripts until thematic saturation was achieved and no substantially new concepts emerged. To enhance analytical rigor, all members of the research team independently reviewed the coded transcripts and discussed discrepancies until consensus was reached[38].

## 2.5 Behavioral Decision Tree Modeling

Decision-tree modeling was used to represent protective-action behavior as a sequence of conditional decisions rather than as an isolated behavioral outcome. This approach builds on the ethnographic decision-tree methodology of Gladwin et al. [26], who demonstrated that qualitative interview accounts of hurricane evacuation can be translated into explicit decision criteria and organized into sequential rules representing alternative behavioral pathways. Their approach is particularly relevant to disaster decision-making because household responses are shaped by combinations of conditions that occur at different stages of an evolving threat rather than by a single predictor. The decision-tree structure also aligns with the Protective Action Decision Model (PADM), which conceptualizes protective action as a sequential process involving receipt and interpretation of environmental and social cues, threat assessment, evaluation of protective alternatives, and implementation of a behavioral response [25]. Accordingly, the decision rules in this study were researcher-defined and informed by PADM, the qualitative interview findings, and established disaster decision-making literature. The resulting framework followed participants from warning reception and evaluation through shelter or evacuation decisions, disaster impact and support, and longer-term adaptation, thereby providing an interpretable representation of how multiple behavioral conditions interact across the protective-action process.

Each de-identified interview transcript was analyzed using Gemini 2.0 Flash [39] with a standardized prompt containing predefined variable definitions, coding rules, and response categories (Yes, No, or Unknown)(See supplementary material SM3). The extracted information was compiled into a structured dataset and organized using predefined conditional rules to construct aggregate behavioral decision trees. This approach follows established practices in structured qualitative analysis [40–42], with researchers defining the analytical framework, verifying the extracted information, and interpreting the resulting decision pathways.

# 3 Findings

## 3.1 Insights from Qualitative Analysis of Household

The qualitative thematic analysis produced six major themes including risk perception, information sources,trust in information sources, risk communication, resource sharing, and aftermath. These themes are elaborated in the following sub-sections.

### 3.1.1 Risk Perception

Participants’ perception of tornado risk was shaped by the interaction of environmental cues, prior disaster experience, and personal beliefs. Many participants described changes in atmospheric conditions, particularly dark or green-colored skies, as immediate indicators of an approaching tornado. As one participant recalled, *“I saw the sky getting green -that classic look.”* These visual observations often prompted heightened awareness and motivated protective action, particularly when combined with official warnings.

Previous tornado experience emerged as another important factor influencing risk perception. For example, one participant explained, *“We’d had tornadoes before. I lost part of my roof in 2011,”* illustrating how prior disaster experience increased perceived vulnerability and encouraged earlier protective actions.

In contrast, some participants demonstrated lower perceived risk despite receiving warnings. Some described tornado chasing as a recreational activity. Religious beliefs also influenced risk perception for some individuals. One participant stated, *“I go outside and rebuke it in the name of Jesus, and it leaves,”* reflecting the role of faith as a lens through which tornado risk was interpreted and managed.

Overall, the findings indicate that tornado risk perception was not determined solely by official warning information but was shaped by the integration of real-time environmental observations, previous disaster experience, personal beliefs, and individual interpretations of risk.

### 3.1.2 Information Sources

Participants relied on a diverse range of information sources to monitor tornado threats, often combining official warnings with digital technologies and interpersonal communication (Figure 2). Frequently reported sources included Wireless Emergency Alerts (WEAs), text message notifications, weather radios, local television broadcasts, weather applications, and social media platforms. Rather than depending on a single source, many participants described using multiple channels to verify warning information and monitor rapidly changing conditions. For example, one participant explained, *“My wife got a text alert, then she turned on the TV,”* illustrating the common practice of cross-checking information across different platforms.

Traditional information sources, particularly local television meteorologists and weather radios, were widely regarded as reliable because they provided continuous updates during rapidly evolving tornado events. In contrast, social media was frequently used for situational awareness but was generally viewed as less reliable due to inconsistent or unverified information. As one participant remarked, *“Facebook*

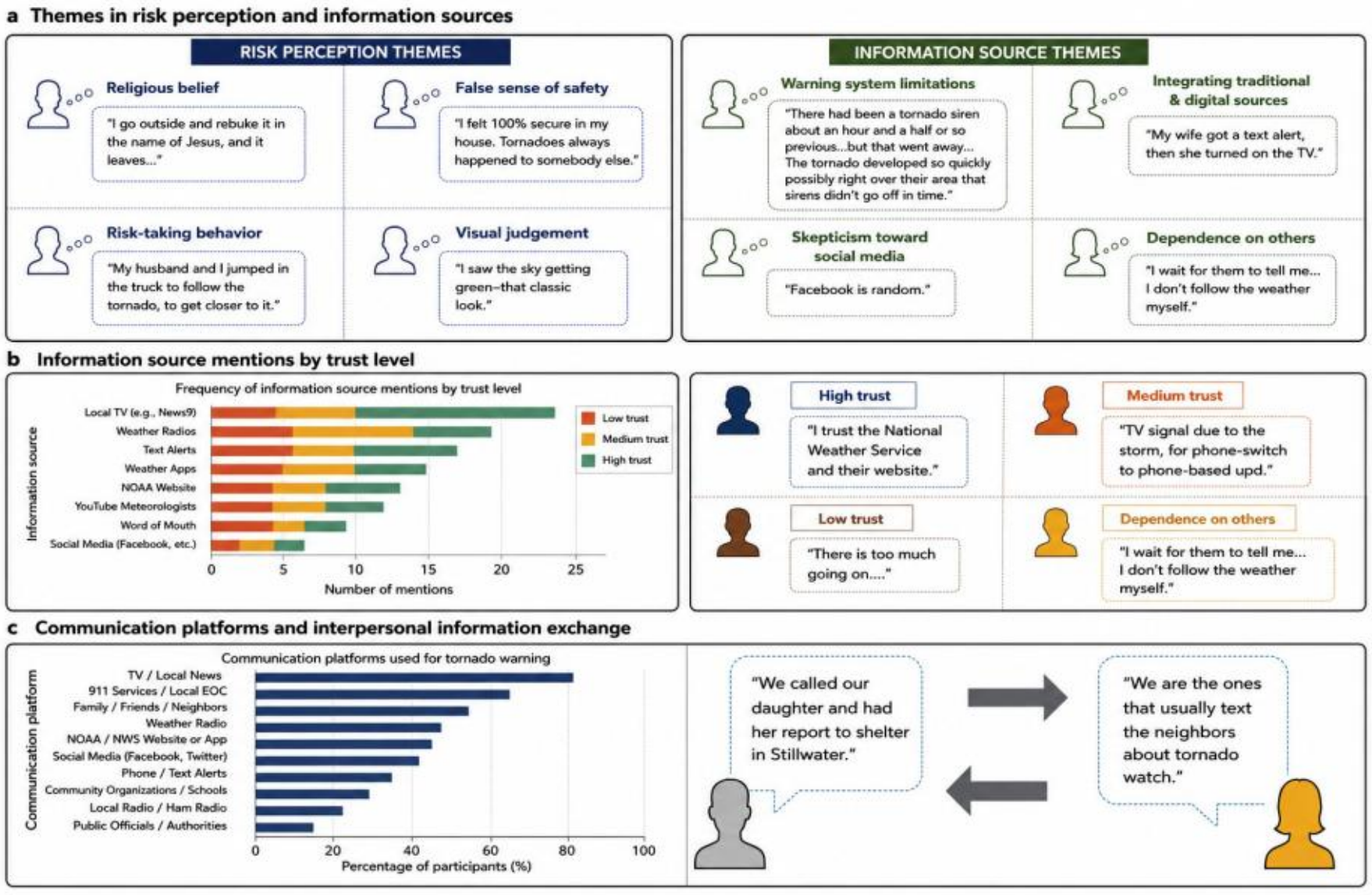

**Fig. 2 Representative participant quotations supporting the major themes identified through thematic analysis.** The figure presents illustrative quotations corresponding to the major themes that emerged during qualitative analysis, providing examples of participants’ experiences related to tornado risk perception, information sources, trust in warning information, risk communication, protective action decision-making, resource sharing, and post-disaster recovery.

*is random,”* reflecting skepticism toward social media as a primary warning source. Several participants also reported using specialized weather applications, such as RadarOmega, to supplement official forecasts by tracking storm movement in real time.

Overall, participants integrated official warning systems, traditional media, digital technologies, and interpersonal communication to develop a comprehensive understanding of tornado threats. These findings suggest that information seeking during tornado events is a dynamic, multi-source process in which individuals actively verify information across multiple communication channels before making protective action decisions.

### 3.1.3 Trust in Information Sources

Participants’ trust in tornado warning information varied considerably across communication channels and was broadly categorized into three levels of trust (Figure 2). **High-trust sources** included official agencies such as the National Oceanic and Atmospheric Administration (NOAA) and the National Weather Service (NWS), local television meteorologists, established news stations (e.g., News 9 and KOCO), and weather radios. These sources were consistently perceived as credible, timely, and accurate. As one participant stated, *“I trust the National Weather Service and their website the most,”* demonstrating a strong reliance on official government information.

**Medium-trust sources** primarily consisted of weather applications such as RadarOmega and WeatherBug. Participants frequently used these applications to monitor storm movement and receive updates, particularly when traditional communication channels became unavailable. One participant explained, *“The TV signal failed due to the storm, forcing us to switch to phone-based updates,”* illustrating how weather applications often served as complementary rather than primary information sources.

**Low-trust sources** included social media platforms, which participants generally perceived as inconsistent, emotionally driven, and susceptible to misinformation. One participant remarked, *“There is too much going on in Facebook,”* reflecting concerns regarding information reliability. Nevertheless, social media remained valuable for localized updates and peer-to-peer communication. For example, another participant noted, *“My husband also posted on Facebook to warn others and give updates.”* Several participants also followed trusted local meteorologists through social media, emphasizing that confidence was often placed in the individual communicator rather than the platform itself. As one participant explained, *“We believe in local meteorologists such as Damon Lane.”*

Trust in information sources was also influenced by digital literacy and access to technology. Participants with limited access to digital platforms frequently relied on family members or neighbors to relay warning information. One participant stated, *“I wait for them to tell me... I don’t follow the weather myself,”* highlighting the importance of interpersonal communication in disseminating warnings.

Overall, participants distinguished between official sources that provided authoritative warnings and informal communication channels that offered confirmation, localized updates, and social support. These findings suggest that effective disaster communication depends not only on the credibility of warning information but also on technological accessibility, trusted messengers, and interpersonal communication networks that reinforce protective action decisions.

### 3.1.4 Risk Communication

Risk communication occurred through a combination of formal institutional channels and informal interpersonal networks (Figure 2). Family members and neighbors played a particularly important role in disseminating tornado warnings and facilitating protective actions. Many participants described actively contacting relatives or neighbors after receiving official warnings. For example, one participant stated, *“We called our daughter and had her report to shelter in Stillwater,”* illustrating how family communication extended warning dissemination beyond the immediate household. Similarly, several participants assumed the role of community information disseminators by notifying neighbors of approaching tornadoes. As one participant explained, *“We are the ones that usually text the neighbors about tornado watch.”* These findings demonstrate that households were not merely recipients of warning information but also active contributors to community risk communication.

However, social media served as valuable tools for rapidly sharing localized information, confirming evolving conditions, and maintaining communication whene traditional channels were disrupted. Consequently, risk communication emerged as a multi-directional process in which official warnings initiated protective actions, while interpersonal communication networks reinforced, validated, and expanded the dissemination of warning information. This interplay between formal warning systems and community-based communication highlights the importance of integrating institutional communication with social networks to support timely protective action during tornado events.

### 3.1.5 Aftermath

Participants described a broad range of post-disaster consequences extending beyond immediate physical damage to include financial hardship, temporary displacement, psychological distress, and long-term adaptation. Although the severity of impacts varied across participants, the recovery process was frequently characterized by multiple interconnected challenges that influenced both household resilience and future preparedness.

Several participants reported substantial damage or complete destruction of their homes, vehicles, and personal belongings. One participant explained, *“Our house was damaged beyond repair... my vehicle was destroyed and so was our son’s,”* while another described the widespread devastation of the surrounding community, stating, *“The entire historic downtown Main Street... only four or five buildings are still standing.”* In addition to property losses, some participants reported physical injuries requiring emergency medical attention, highlighting the immediate health consequences of the tornadoes.

Recovery was frequently complicated by delays in insurance claims, administrative barriers, and limited financial assistance. Although many participants were insured, obtaining compensation was often slower than expected. As one participant noted, *“Someone listed our house as livable that pushed us back two weeks on getting any assistance.”* Others described paying substantial out-of-pocket expenses because of policy limitations or underinsurance. Temporary displacement was common, with participants relocating to hotels, recreational vehicles (RVs), Airbnb accommodations, or the homes of family and friends.

Beyond material losses, participants consistently shared feelings of shock, anxiety, uncertainty, and persistent fear remained long after the tornado had passed, particularly during subsequent severe weather events. One participant reflected, *“I forgot to brush my teeth... that showed me my mental state,”*. Faith, family support, pets, and community relationships frequently emerged as important coping mechanisms that helped participants regain emotional stability. Both formal and informal support networks played important roles during recovery. Participants reported receiving assistance from organizations such as FEMA, the American Red Cross, local churches, and volunteer groups, while neighbors, family members, and community organizations provided shelter, emotional support, and practical assistance. One participant explained, *“We got assistance from Red Cross and from Ryan Hall’s squad.”* Nevertheless, several respondents described administrative and logistical barriers, including restricted access to damaged properties and delays caused by identity verification requirements, which prolonged the recovery process.

## 3.2 Insights from Qualitative Analysis of Small Business Owners

The qualitative findings from small businesses highlight the challenges faced by business owners during tornado events, particularly regarding warning awareness, shelter accessibility, operational disruptions, and recovery. Participants demonstrated high weather awareness, frequently monitoring updates through mobile devices and responding to sirens and warnings. As one participant noted, “Everybody was tracking the weather on their telephones,” while another recalled that “the sirens went up about 30 minutes before.” Despite receiving warnings, limited shelter availability and mobility constraints affected protective-action decisions, with participants reporting, “We don’t have a safe room” and “Route was blocked; kept turning around.” Tornado impacts extended beyond immediate property damage, including roof damage, prolonged power outages, and business interruptions. One participant reported that the “Office closed 45 days; worked from home,” while another experienced no electricity for six weeks. Financial challenges were further intensified by inadequate insurance coverage, with one participant describing being “definitely under-insured.” Recovery was also affected by inefficiencies in external aid distribution, although community support played an important role, as reflected in the statement, “There was a lot of good people that came to help.” Additionally, emotional and psychological consequences, including stress and trauma, influenced decision-making and recovery. Overall, the findings suggest that small-business protective-action decisions involve not only immediate safety concerns but also infrastructure dependencies, operational continuity, resource constraints, and community support, all of which shape business recovery and long-term resilience.

## 3.3 Protective-Action Decision Making Informed Analysis

Household protective-action decisions during tornado events involve interpreting warning information, assessing imminent threats, and identifying feasible responses under uncertainty and time constraints. Guided by the Protective Action Decision Model (PADM), this analysis examines how warning reception, threat appraisal, shelter accessibility, and household circumstances influenced protective-action decisions. Two complementary analyses were conducted: detailed decision-sequence reconstruction from four purposively selected, information-rich household interviews ((Figure 3)) and a broader decision-tree analysis of 101 coded household cases (Figure 4)

### 3.3.1 Individual Household Decision Sequences

Individual and household decision-making plays a critical role in shaping protective actions during tornado events, as individuals must interpret warning information, assess potential threats, and determine feasible protective actions under limited time and uncertain conditions.Four household interviews were purposively selected from the 101 household cases for detailed sequential analysis because they provided particularly rich accounts of participants’ decision-making before, during, and after tornado impact. These information-rich cases enabled an in-depth examination of how warning interpretation, threat perception, and situational constraints shaped distinct protective-action pathways.

Interviewee A was highly weather-aware but initially underestimated the tornado threat. Outdoor sirens prompted the household to enter a detached storm shelter approximately five minutes before impact, despite medical and pet-care constraints. Interviewee B’s household received warning information but underestimated the immediate threat and could not reach its usual interior protective space before impact. Interviewee C heard an earlier siren but did not perceive imminent danger, partly reflecting previous residential experience and seasonal expectations. With no residential storm shelter, the participant relied on reactive protection when her husband pulled her to the floor during impact. Interviewee D had an equipped underground shelter but reported no actionable tornado-specific warning before impact, initially interpreting the conditions as hail or severe weather. Consequently, she covered her head with a blanket during impact rather than using the shelter.

These contrasting sequences demonstrate that warning reception and shelter availability do not necessarily translate into timely protective action. Consistent with PADM, behavioral responses depended on how participants interpreted threat severity and imminence, evaluated protective options, and navigated situational constraints. Importantly, the cases distinguish anticipatory sheltering (A), an intended but incomplete protective response (B), and reactive protection during impact (C and D). Post-impact experiences further revealed differences in recovery resources and outcomes. Despite successful sheltering, Interviewee A experienced prolonged displacement and rebuilding challenges. Interviewee B relied initially on a friend for transportation and temporary accommodation before receiving insurance-supported housing. Interviewee C encountered zoning-related rebuilding delays despite institutional and informal assistance, while Interviewee D relocated to a replacement home but reported persistent psychological distress. These cases illustrate how immediate protective-action outcomes and subsequent recovery trajectories can differ.

### 3.3.2 Cross-Case Decision-Tree Analysis

The decision-tree (Fig. 4) summarizes the sequence of protective-action decisions constructed from the qualitative coding of 101 participant cases. The first predefined decision node concerned whether participants reported receiving tornado warning information. Only 14 cases (13.9%) followed the warning-received pathway, whereas 87 cases (86.1%) were classified as having no warning or unclear warning information. The decision pathway highlights the potential importance of the availability and clarity of warning information rather than by an independent decision to act. Among the 14 participants who received warning information, nine (64.3%) reported that the warning was issued with sufficient lead time. Of these nine cases, four (44.4%) subsequently reported trusting or confirming the credibility of the warning information. This sequential pattern indicates that warning receipt alone was insufficient to trigger protective action. Instead, within this decision pathway, participants progressed toward protective behavior only when warning information was both timely and perceived as credible, highlighting the importance of trust as an intermediary between warning dissemination and behavioral responses. The next decision pathway demonstrates the importance of shelter availability. Of the four cases reaching this stage, two (50%) reported access to a safe shelter, both of whom subsequently took shelter. No evacuation was documented along this particular pathway. Consequently, sheltering was the reported protective action among the cases progressing through this pathway. This suggests that immediate access to a safe location was an important contextual factor associated with protective responses during tornado events. The lower branches of the tree describe post-sheltering outcomes and recovery pathways. The post-disaster recovery assessment was conducted independently across all 101 interview narratives, identifying eight cases that reported direct tornado impacts. Among these eight cases, two (25%) experienced resource constraints during recovery, whereas the remaining six (75%) reported no such constraints. Of the six cases progressing through the subsequent decision node, two (33.3%) reported relying on informal support networks, including family members, neighbors, and the broader community, while the remaining four (66.7%) reported no reliance or provided insufficient information regarding community support.Although the number of cases is limited, these findings suggest that community-based support played a more prominent role than formal emergency services during the immediate recovery process. Finally, the decision tree provides limited evidence of long-term behavioral adaptation following the tornado event. Only one of the eight shelter-based cases reported adopting sustained preparedness or behavioral changes, whereas the remaining seven either reported no adaptation or provided insufficient evidence to assess long-term change. This pattern suggests that successful protective action during the emergency did not necessarily translate into enduring preparedness behaviors. Instead, the decision tree distinguishes immediate protective response from post-event adaptation, indicating that while participants often acted effectively during the event, comparatively few described longer-term learning or resilience-building following the disaster.

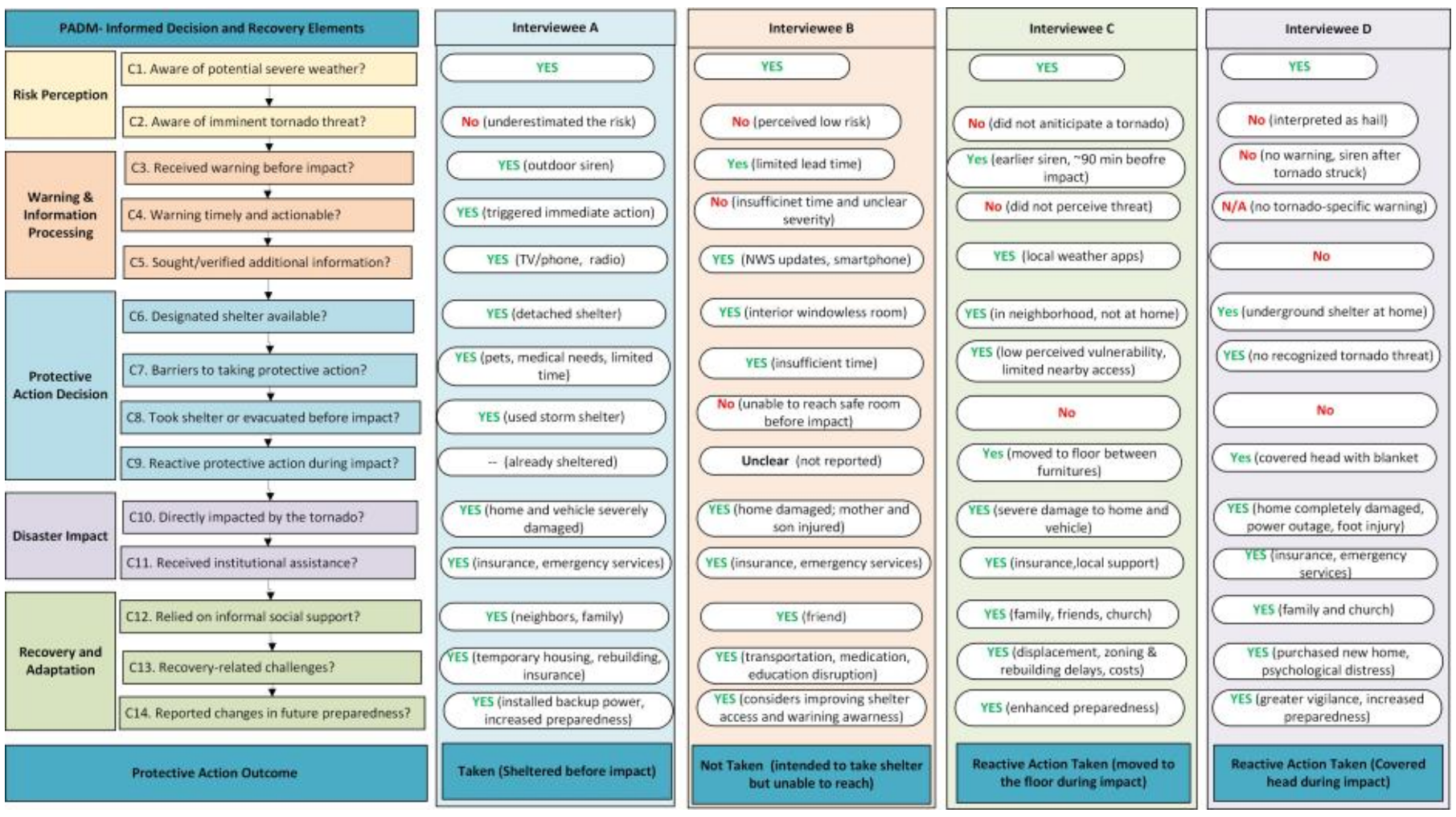

| PADM- Informed Decision and Recovery Elements | | Interviewee A | Interviewee B | Interviewee C | Interviewee D |
|---|---|---|---|---|---|
| **Risk Perception** | C1. Aware of potential severe weather? | YES | YES | YES | YES |
| | C2. Aware of imminent tornado threat? | No (underestimated the risk) | No (perceived low risk) | No (did not aniticipate a tornado) | No (interpreted as hail) |
| **Warning & Information Processing** | C3. Received warning before impact? | YES (outdoor siren) | Yes (limited lead time) | Yes (earlier siren, ~90 min beofre impact) | No (no warning, siren after tornado struck) |
| | C4. Warning timely and actionable? | YES (triggered immediate action) | No (insufficinet time and unclear severity) | No (did not perceive threat) | N/A (no tornado-specific warning) |
| | C5. Sought/verified additional information? | YES (TV/phone, radio) | YES (NWS updates, smartphone) | YES (local weather apps) | No |
| **Protective Action Decision** | C6. Designated shelter available? | YES (detached shelter) | YES (interior windowless room) | YES (in neighborhood, not at home) | Yes (underground shelter at home) |
| | C7. Barriers to taking protective action? | YES (pets, medical needs, limited time) | YES (insufficient time) | YES (low perceived vulnerability, limited nearby access) | YES (no recognized tornado threat) |
| | C8. Took shelter or evacuated before impact? | YES (used storm shelter) | No (unable to reach safe room before impact) | No | No |
| | C9. Reactive protective action during impact? | -- (already sheltered) | **Unclear** (not reported) | Yes (moved to floor between furnitures) | Yes (covered head with blanket |
| **Disaster Impact** | C10. Directly impacted by the tornado? | YES (home and vehicle severely damaged) | YES (home damaged; mother and son injured) | YES (severe damage to home and vehicle) | YES (home completely damaged, power outage, foot injury) |
| | C11. Received institutional assistance? | YES (insurance, emergency services) | YES (insurance, emergency services) | YES (insurance,local support) | YES (insurance, emergency services) |
| **Recovery and Adaptation** | C12. Relied on informal social support? | YES (neighbors, family) | YES (friend) | YES (family, friends, church) | YES (family and church) |
| | C13. Recovery-related challenges? | YES (temporary housing, rebuilding, insurance) | YES (transportation, medication, education disruption) | YES (displacement, zoning & rebuilding delays, costs) | YES (purchased new home, psychological distress) |
| | C14. Reported changes in future preparedness? | YES (installed backup power, increased preparedness) | YES (considers improving shelter access and warining awarness) | YES (enhanced preparedness) | YES (greater vigilance, increased preparedness) |
| **Protective Action Outcome** | | **Taken (Sheltered before impact)** | **Not Taken (intended to take shelter but unable to reach)** | **Reactive Action Taken (moved to the floor during impact)** | **Reactive Action Taken (Covered head during impact)** |

**Fig. 3** PADM-informed comparison of protective-action and recovery sequences across four information-rich household interviews.

Together, the two analyses demonstrate how household protective-action pathways emerge through interactions among warning information, threat appraisal, protective-action feasibility, and available resources. The four interviews provide contextual insight into the timing and mechanisms of decisions, while the broader decision tree summarizes the behavioral patterns documented across the coded cases. Extending the analysis to recovery further highlights the role of resource accessibility and informal support in shaping post-disaster experiences.

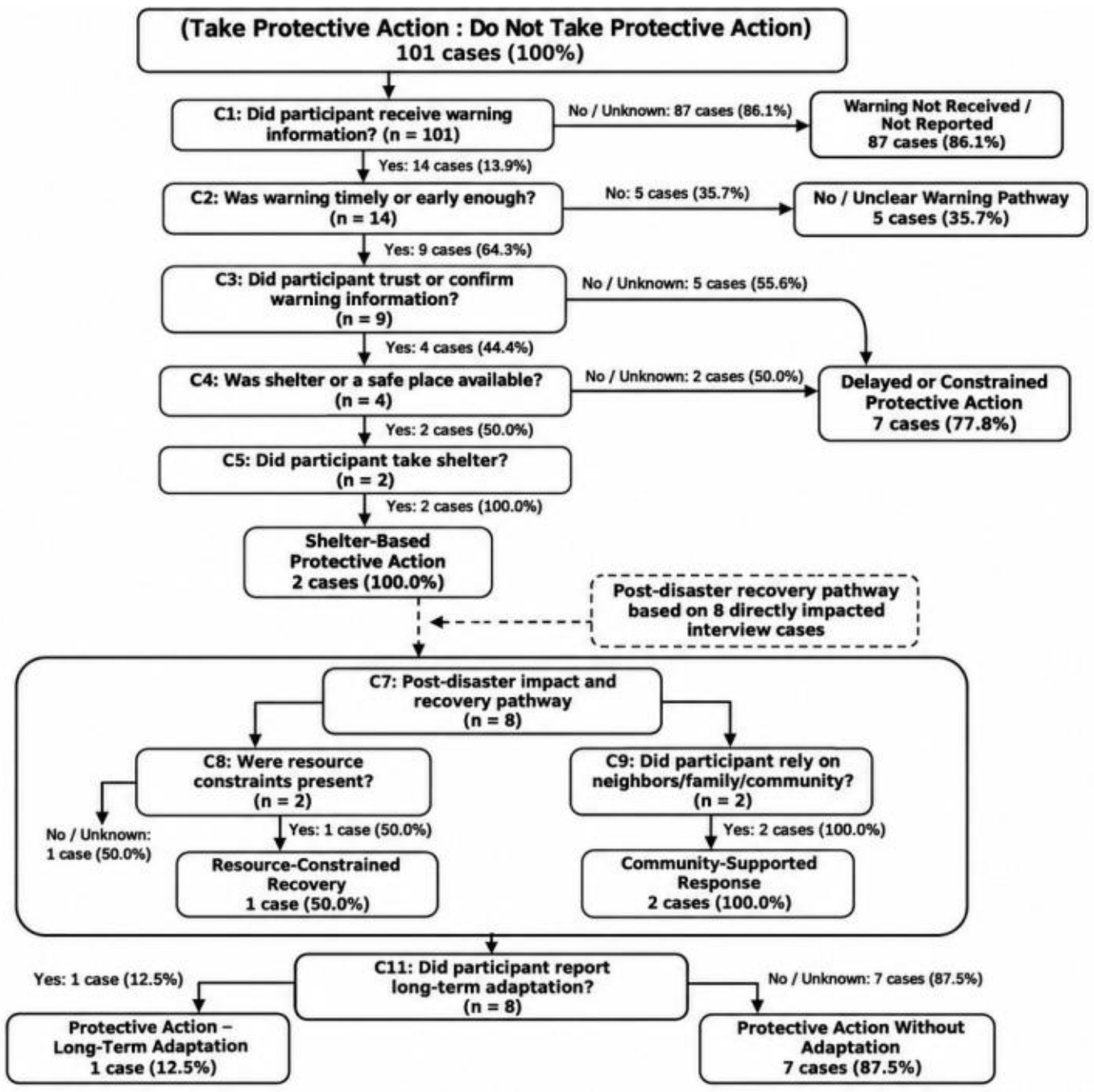

**Fig. 4** Decision tree illustrating the sequential protective action decision-making pathway for household.

### 3.3.3 Small Business Owners’ Decision Sequence

The small-business decision tree (Figure 5) illustrates how warning receipt, shelter availability, infrastructure disruptions, and operational constraints shaped protective-action decisions and business continuity. Of the eight business owners, seven (87.5%) reported receiving warning information, while one (12.5%) followed the no-warning or unclear-warning pathway. Among the seven participants who received warnings, six (85.7%) reported that the warnings were sufficiently timely to take protective action. However, only two of the seven cases (28.6%) assessed for shelter availability reported access to a safe shelter, and both subsequently moved to a safe place before the tornado. The remaining five cases (71.4%) lacked adequate shelter access or provided insufficient information regarding shelter availability, highlighting a potential barrier between warning awareness and protective response. Following the tornado, direct impacts, infrastructure disruptions, and operational capacity shaped the subsequent recovery pathways. Both businesses in the shelter-accessible pathway experienced direct tornado impacts and major property damage, but only one (50%) continued operations within a week. Among the five businesses in the no-shelter or unclear-shelter pathway, four (80%) experienced direct tornado impacts. Of these four businesses, two (50%) reported having access to power and communication services, while the remaining two experienced disruptions or had unclear access to these services. Among the two businesses with access to power and communication, only one was able to operate or work remotely. These findings indicate that timely warning reception alone may not ensure effective protective action or business continuity. Shelter accessibility, infrastructure reliability, and remote-work capacity emerged as important factors shaping small-business preparedness, response, and recovery.

Consistent with the Sendai Framework 2015–2030, the combined findings from households and small businesses highlight the importance of integrating behavioral, infrastructural, and contextual factors into disaster risk reduction. Addressing barriers related to warning interpretation, shelter accessibility, resource availability, and social support could strengthen people-centered early warning systems and inform more targeted protective-action and recovery strategies for households and small businesses.

## 3.4 Validation

To complement and externally assess the behavioral decision pathways identified through interviews, an independent dataset of approximately 2000 geo-tagged tweets was obtained through the X (formerly Twitter) API [5]. Tweets from the 2022 tornado season were filtered by geographic relevance to Oklahoma and tornado-related keywords. Following the removal of duplicates, non-English posts, URLs, mentions, emojis, and other non-informative content, the text was normalized through tokenization, stop-word removal, and lemmatization. BERT-based topic modeling was employed to identify semantically similar discussions and extract dominant communication themes [5, 43–45]. These themes were subsequently compared with interview-derived findings and decision pathways to assess the consistency of risk communication, protective action, and recovery-related patterns across independent data sources, without assuming direct correspondence between interview participants and social media users (Figure 1).

To evaluate the potential of Large Language Models (LLMs) in qualitative disaster research, the coding framework generated through LLM-assisted analysis was compared with the conventional thematic analysis conducted using.Rather than measuring statistical agreement, the comparison examined the conceptual correspondence between the themes and sub-themes identified by the two analytical approaches. This comparison showed substantial conceptual similarity between the two approaches, particularly in the identification of warning interpretation, information trust and verification, shelter decisions, resource availability, community support, and post-event adaptation. Similar human–LLM comparisons have been used in previous qualitative research to evaluate the consistency of automated analysis with researcher interpretations [41, 42]. The comparison further demonstrated that the LLM was particularly effective in identifying relationships among concepts and synthesizing behavioral patterns across multiple interviews, whereas the human analysis retained greater contextual richness, participant-specific experiences, and nuanced interpretations (See supplementary material SM 2). These findings suggest that LLM-assisted qualitative analysis can substantially improve analytical efficiency while preserving the overall conceptual structure of the data. Nevertheless, researcher oversight remains essential for validating participant quotations, interpreting contextual meaning, and ensuring methodological rigor.

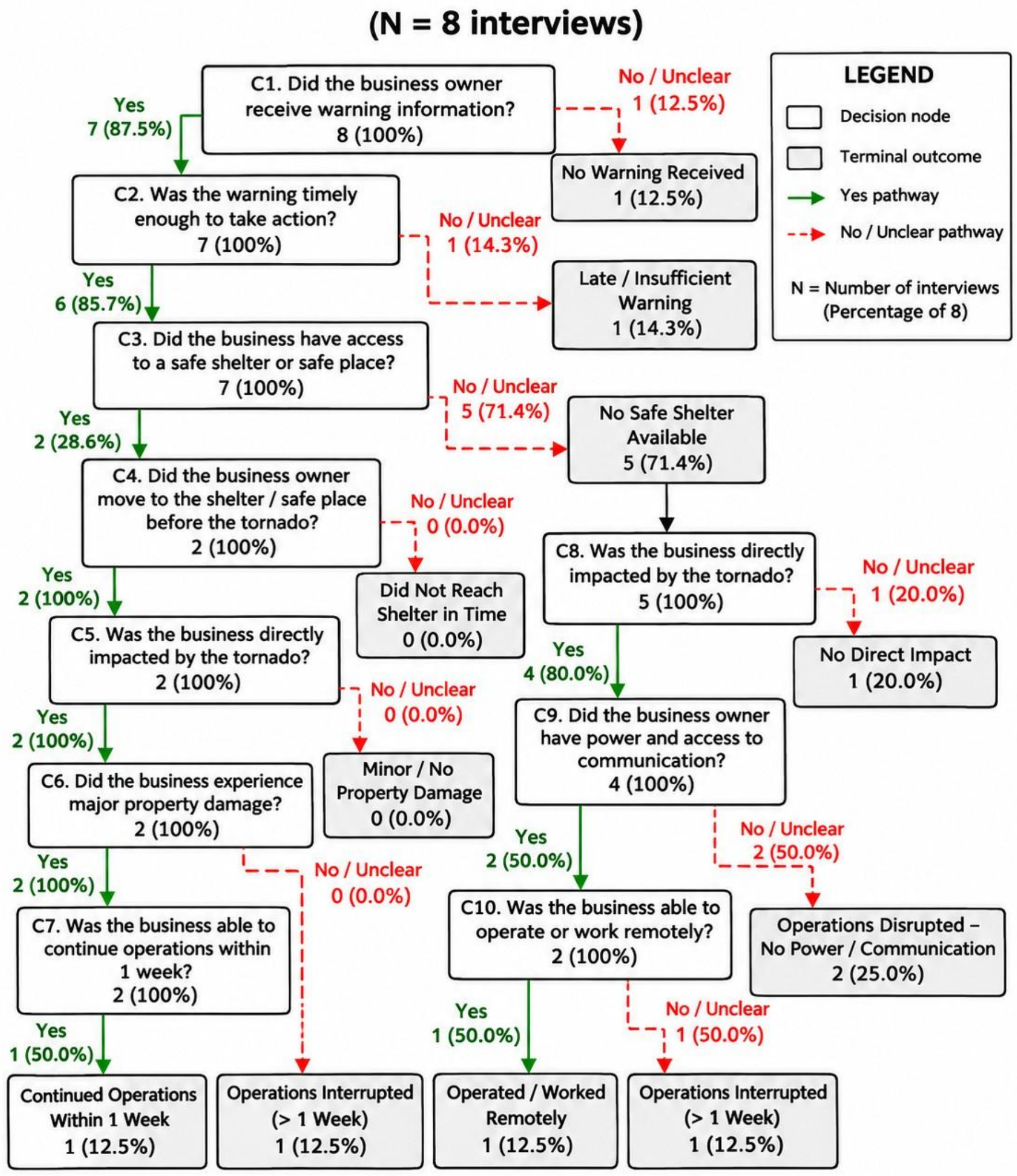

**Fig. 5** Decision tree illustrating the sequential protective action decision-making pathway for small business owners.

# 4 Conclusion

This study examined the sequential protective-action decisions of households and small-business owners during major tornado events in Oklahoma using 109 semi-structured interviews. The findings suggest that protective-action decisions were associated not only with warning availability but also with individuals’ interpretation of threat information, perceived vulnerability, and assessment of the feasibility of protective responses. While one highly weather-aware participant reported uncertainty in assessing imminent threats, others reported underestimating the threat due to the unexpected nighttime or November occurrence of tornadoes. Interview narratives suggest that shelter availability alone may not ensure timely protective action, as warning interpretation, limited response time, household responsibilities, and physical constraints were identified as factors associated with whether and when participants sought protection.

The analysis informed by PADM identified distinct pathways involving anticipatory sheltering, inability to complete intended protective actions, and reactive protection during impact. Four interviews of tornado-affected individuals were analyzed in detail to illustrate individual decision sequences, while the 101 coded cases were used to identify broader patterns and construct the consolidated decision tree. This study complements thematic analysis with decision-tree modeling to examine how protective-action decisions unfold over time. In contrast to the hurricane evacuation decision-tree framework developed by Gladwin et al [26] which emphasizes location-based risk assessment, the proposed tornado decision-tree structure begins with warning reception and interpretation, reflecting the importance of rapid threat recognition under short warning lead times. Participants narrated varying protective-action outcomes and subsequent recovery experiences, identifying access to insurance, social networks, institutional assistance, and financial resources as important factors in post-disaster recovery. Small-business owners also reported challenges related to infrastructure disruptions, operational continuity, and financial recovery.

This study has several limitations that should be considered when interpreting the findings. First, the analysis relies on self-reported interview data, which may be subject to recall bias and subjective interpretation of past experiences. Second, as the study focuses on households and small-business owners affected by specific tornado events in Oklahoma, the findings may not be directly generalizable to other geographical regions, populations, or hazard contexts. Furthermore, the qualitative coding and decision-tree construction may be influenced by researcher interpretation. Future research could address these limitations through larger-scale surveys and quantitative analyses to evaluate the relative importance of identified factors, estimate the likelihood of different decision pathways, and assess the applicability of the proposed framework across diverse populations and hazard contexts.

These findings have practical implications for emergency management, particularly in improving the clarity and timeliness of warning communication, supporting rapid threat interpretation, addressing household-specific barriers to protective action, and strengthening formal and informal recovery networks. The proposed framework offers a systematic approach for identifying decision points where targeted interventions may improve preparedness and response. The qualitative codes and decision sequences also provide a foundation for survey-based studies to quantitatively assess the relative influence of informational, behavioral, and contextual factors on protective-action decisions.

**Acknowledgements.** The research presented in this paper was supported by the National Science Foundation under Grant No. CAREER-2339100. Any opinions, findings, conclusions, and recommendations expressed are those of the authors and do not necessarily reflect the views of the National Science Foundation.

**Data Availability.** Data and interview questions will be made available upon a reasonable request once the work is published.

**Author Contribution.** The authors confirm contribution to the paper as follows: study conception and design: S. Subah, A. Sadri, H. Gladwin; data collection: S. Subah, S.Gachunga A. Sadri; analysis and interpretation of results: S. Subah, R. Bhattarai, A. Sadri, H. Gladwin. draft manuscript preparation: S. Subah, R. Bhattarai, A.Sadri, H. Gladwin. All authors reviewed the results and approved the final version of the manuscript.